\documentclass[10pt,a4paper]{article}

\newcommand{\bfb}{{\mathbf b}}

\newcommand{\bft}{{\mathbf t}}

\newcommand{\bfv}{{\mathbf v}}

\newcommand{\bfx}{{\mathbf x}}

\newcommand{\bfA}{{\mathbf A}}
\newcommand{\bfB}{{\mathbf B}}

\newcommand{\nn}{\nonumber}

\newcommand{\bsx}{\boldsymbol{x}}

\usepackage{graphicx}% Include figure files
\usepackage{epstopdf, epsfig}
\usepackage{amsfonts}
\usepackage{amssymb}
\usepackage[T1]{fontenc}
\usepackage{mathtools}
\usepackage{amsfonts}
\usepackage{dcolumn}% Align table columns on decimal point
\usepackage{bm}% bold math
\usepackage[export]{adjustbox}
\usepackage{wrapfig}
\usepackage{lipsum}
\usepackage{authblk}
\usepackage[font=small,labelfont=bf]{caption}
\usepackage{booktabs}
\allowdisplaybreaks
\usepackage[titletoc,toc,title]{appendix}

\usepackage{blindtext}
\usepackage[a4paper,
bindingoffset=0.2in,
left=1in,
right=1in,
top=1in,
bottom=1in,
footskip=.25in]{geometry}

\usepackage{hyperref}
\hypersetup{
	colorlinks=true,
	linkcolor=red,
	filecolor=magenta,      
	urlcolor=cyan,
	citecolor = cyan,
}

\usepackage[style=ieee, citestyle=numeric-comp, backend=biber]{biblatex}

\title{Analytic three-dimensional toroidal MHD equilibria \\
	with non-parallel flow}
\author[1]{D. A. Kaltsas\thanks{d.kaltsas@uoi.gr}}
\author[2]{A. Evangelias}
\author[1]{A. Kuiroukidis}
\author[1]{G. N. Throumoulopoulos}
\affil[1]{Department of Physics, University of Ioannina, Ioannina GR 451 10, Greece}
\affil[2]{Renaissance Fusion, 38600 Fontaine, France}

\date{}

\begin{document}

\maketitle
\vspace{-10mm}
\begin{abstract}

We construct exact, non-axisymmetric, three-dimensional (3D)
magnetohydrodynamic equilibria with isotropic pressure,
nested toroidal magnetic surfaces and incompressible
flows non-parallel to the magnetic field.
The construction extends the first analytic equilibrium
family reported in [M. Landreman, arXiv:2609.26742 (2026)],
including its generalization without stellarator symmetry
[O. Issan et al., arXiv:2610.07304 (2026)]. The magnetic and velocity fields share a first integral whose level sets define common invariant surfaces to which both fields are tangent.
A flow profile depending on this integral controls
the magnetic rotational transform and its shear.
For a constant flow profile function, additional single-valued first
integrals can be found under appropriate
resonance conditions yielding distinct families of nested magnetic
and stream surfaces. These secondary families coexist with the common
invariant surfaces, illustrating the nonuniqueness of invariant
surface families under resonance conditions. The plasma pressure follows explicitly from steady
momentum balance, and its isosurfaces generally differ
from both the magnetic and stream surfaces.
These solutions provide an analytic setting for examining
the relation between magnetic, stream, and pressure
surfaces in 3D equilibria.

\end{abstract}

\section{Introduction}
The existence of smooth toroidal three-dimensional (3D) magnetohydrodynamic
(MHD) equilibria with nested toroidal magnetic surfaces and
non-constant pressure has long been a fundamental question
in magnetic confinement theory. Grad conjectured that such
magnetostatic equilibria could not form smooth families outside
certain symmetric classes~\cite{Grad1967,Grad1985}.
Recent constructions have provided counterexamples to this
conjecture. Specifically, in \cite{GomezSerrano2026} the authors
established the existence of smooth non-axisymmetric equilibria
with nested toroidal pressure surfaces. Landreman~\cite{Landreman2026}
constructed two explicit analytic families with finite rotational
transform: one with uniform rotational transform and another
with finite magnetic shear. Issan et al.~\cite{Issan2026} subsequently
generalized both families to configurations without stellarator
symmetry. Related constructions of three-dimensional equilibria with nested toroidal magnetic surfaces have also been reported for plasmas with anisotropic pressure~\cite{Kaltsas2026b,Bhattacharjee2026}.

In magnetostatic equilibrium, force balance implies
$\bfB\cdot\nabla P=0$, so the isobaric surfaces are also
magnetic surfaces. With plasma flow, the inertial term
generally allows pressure variation along magnetic field
lines. Consequently, isobaric surfaces need not be invariant
under either the magnetic or the velocity field and they depart from the magnetic surfaces. Note that for field-aligned flows, magnetic surfaces are also
stream surfaces, whereas non-parallel flows allow these
surface families to differ. 

In this work, we extend Landreman's \cite{Landreman2026}
first analytic family, including its generalization by
Issan et al. \cite{Issan2026}, by constructing exact 3D equilibria with incompressible, generally non-parallel flows, featuring
isotropic pressure and nested toroidal magnetic surfaces
in non-axisymmetric geometry. We show how the flow profile
controls magnetic shear while preserving the common
invariant tori of the magnetic and velocity fields.
Under simultaneous resonance conditions, additional
first integrals of these fields define distinct nested magnetic and
velocity surface families, whose relation to the pressure
isosurfaces is visually examined. To our knowledge, this is the first explicit analytic construction of non-axisymmetric ideal MHD equilibria with isotropic pressure, nested toroidal magnetic surfaces, and flows non-parallel to the magnetic field.

\section{Three-dimensional equilibria with non-parallel flow}
\subsection{Equilibrium construction}
We consider ideal MHD equilibria with incompressible flows  of arbitrary direction. In units where $\mu_0=1$, the steady-state MHD equations are expressed as:
\begin{eqnarray}
	(\nabla\times\bfB)\times\bfB
	-\rho(
	\bfv\cdot\nabla)
	\bfv
	=\nabla P,
	\label{momentum_eq}\\
	\nabla\cdot(\rho\bfv)=0,
	\label{continuity}\\
	\bfv\times\bfB=\nabla\Phi,
	\label{Ohms_law}\\
	\nabla\cdot\bfB=0,
	\qquad \nabla\cdot\bfv=0,
	\label{div-free_field}
\end{eqnarray}
where $P$ is the plasma pressure, $\rho$ is the mass density, and $\Phi$ is the electrostatic potential. From the steady-state continuity equation \eqref{continuity} and the incompressibility condition \eqref{div-free_field}, it follows that the mass density $\rho$ is constant along the velocity streamlines (i.e., $ \bfv\cdot \nabla \rho =0$). Also, from Ohm's law \eqref{Ohms_law} it follows that the magnetic field lines and the velocity streamlines are tangent to the equipotential surfaces, since $\bfB\cdot\nabla \Phi=\bfv\cdot\nabla\Phi=0$.

Our starting point is the first family of static equilibria
constructed by Landreman in \cite{Landreman2026} characterized by nested toroidal magnetic surfaces and a
uniform rotational transform $\iota=2$, which can be
obtained by elliptically stretching an axisymmetric
Solov'ev equilibrium~\cite{Solovev1968}. Issan et al.~
\cite{Issan2026} extended this construction to configurations
without stellarator symmetry by introducing an up-down asymmetric term into the Solov'ev seed solution. In cylindrical coordinates $(R,\phi,Z)$, the initial axisymmetric
equilibrium  is described by the poloidal flux function 
$\Psi_0(R,Z)=\alpha Z^2+\frac{\beta}{4}(R^2-1)^2+\gamma R^2Z$, which satisfies the Grad--Shafranov (GS) equation \cite{Grad1958,Shafranov1958,Shafranov1966,Solovev1968} $\Delta^*\Psi_0=2\alpha+2\beta R^2$ , where $\Delta^*:=R\partial_R \left(R^{-1}\partial_R\right)+\partial_Z^2$. Here, $\alpha$ and $ \beta$ are free parameters (set to unity in \cite{Landreman2026,Issan2026}), while $\gamma$ controls the up-down asymmetry. The three-dimensional field is then obtained as
$\bfB_s(\bsx)=L\bfB_{0s}(L^{-1}\bsx)$, where
$L=\mathrm{diag}(a,b,1)$ stretches the two horizontal
Cartesian directions $x=R\cos\phi$ and $y=R\sin\phi$.  Here, $ \bfB_{0s}=H(\Psi_0)\nabla\phi+\nabla\phi\times\nabla\Psi_0$ is the axisymmetric magnetic field with $H(\Psi_0)=\sqrt{\alpha\beta - 4\alpha \Psi_0}$. The subscript $s$ denotes static equilibrium.

To incorporate flow, we first construct an axisymmetric
equilibrium with incompressible, generally non-parallel
velocity and subsequently apply the same spatial
transformation as in \cite{Landreman2026} to both fields.
Denoting the poloidal magnetic flux function of the axisymmetric equilibrium by $\psi_0$ and introducing $D(\psi_0):=1-M^2(\psi_0)$, where $M$ is the poloidal Alfven Mach number $M^2=v_{p}^2/v_{Ap}^2$, the governing equation for $\psi_0(R,Z)$ is then given by the generalized Grad-Shafranov equation \cite{Tasso1998,Simintzis2001}:
\begin{eqnarray}
	D\Delta^*\psi_0 + \frac{D'}{2}|\nabla\psi_0|^2 + \frac{1}{2}\left(\frac{\chi^2}{D}\right)' +R^2 P_s' + \frac{R^4}{2}\left[\frac{\rho(\Phi')^2}{D}\right]'=0\,, \label{ggse_1}
\end{eqnarray}
where $P_s(\psi_0)$ and $\chi(\psi_0)$ are flux functions
that reduce to the plasma pressure and $RB_\phi$,
respectively, in the static limit and primes denote derivatives
with respect to $\psi_0$. The magnetic and momentum density fields are expressed as:
$$\bfB_0=I(R,Z)\nabla\phi +\nabla\phi \times \nabla\psi_0\,, \quad \rho\bfv_0 = \Theta(R,Z) \nabla \phi + \nabla\phi\times \nabla F\,,$$ with the following relations: $F=F(\psi_0)$, $\rho=\rho(\psi_0)$, $M = F'/\sqrt{\rho}$, $I=(\chi(\psi_0) - R^2\Phi' F')/D$, and $\Theta = (\chi(\psi_0) F' - R^2 \rho \Phi' )/D$. For a comprehensive derivation of these equilibrium equations see \cite{Tasso1998}. Finally, the plasma pressure $P(R,Z)$ in the presence of flow is given by:
\begin{eqnarray}
	P(R,Z) = P_s(\psi_0) - \rho \left[\frac{v^2}{2} - \frac{R^2(\Phi')^2}{D}\right]\,. \label{tot_press_1}
\end{eqnarray}
 For $D>0$, the generalized Grad-Shafranov equation \eqref{ggse_1} can be simplified by applying the integral transformation $u_0(\psi_0) = \int_0^{\psi_0} \sqrt{D(g)} \, dg$ \cite{Morrison1986,Clemente1993,Simintzis2001}. Under this transformation, the equation takes the form:
\begin{eqnarray}
	\Delta^*u_0 + \frac{1}{2} \frac{d H^2}{du_0} + R^2 \frac{dP_s}{du_0} + \frac{R^4}{2}\frac{d}{du_0}\left[\rho \left(\frac{d\Phi}{du_0}\right)^2\right]=0\,, \label{ggse_2}
\end{eqnarray}
where $H^2(u_0) = \chi^2(u_0)/D(u_0)$. Note that henceforth, flux functions are regarded as functions of $u_0$ through $\psi_0=\psi_0(u_0)$, without changing their
notation.  
Choosing $\sqrt{\rho} (d\Phi/du_0)=\eta =const.$, $(1/2)d(\chi^2/D)/du_0 =-2\alpha$ and $dP_s/du_0 = -2\beta$, Eq.~\eqref{ggse_2} reduces to $\Delta^*u_0=2\alpha+2\beta R^2$ and admits the solution   
\begin{eqnarray}
	u_0(R,Z)= \Psi_0(R,Z) = \alpha Z^2 + \beta(R^2-1)^2/4 + \gamma R^2 Z\,. \label{Solovev_1}
\end{eqnarray}
 The axisymmetric magnetic and velocity fields which correspond to solution \eqref{Solovev_1} are given by
\begin{eqnarray}
	\bfB_0 = \frac{\chi(u_0)/\sqrt{D(u_0)}-\eta M(u_0)R^2}{\sqrt{D(u_0)}}\nabla \phi + \frac{\nabla \phi\times \nabla u_0}{\sqrt{D(u_0)}}= \frac{\bfb_0 - M(u_0) \eta \bft}{\sqrt{D(u_0)}}\,, \label{B_0}\\
	\bfv_0 = \frac{M(u_0)\chi(u_0)/\sqrt{D(u_0)}-\eta R^2}{\sqrt{\rho(u_0)D(u_0)}}\nabla \phi + \frac{M(u_0)}{\sqrt{\rho(u_0)D(u_0)}}\nabla\phi\times \nabla u_0  = \frac{M(u_0)\bfb_0 -  \eta \bft}{\sqrt{\rho(u_0)}\sqrt{D(u_0)}}\,, \label{v_0}
\end{eqnarray}
where $\bft = R^2\nabla\phi$,  $\bfb_0= H(u_0)\nabla\phi +\nabla \phi \times \nabla u_0$ and $H(u_0)= \chi(u_0)/\sqrt{D(u_0)}= \sqrt{\alpha \beta - 4\alpha u_0}$. Substituting \eqref{B_0} and \eqref{v_0} into the momentum equation \eqref{momentum_eq} we can readily verify that 
\begin{eqnarray}
	\bfB_0\cdot\nabla \bfB_0 - \rho \bfv_0\cdot\nabla \bfv_0 = \nabla \Pi_0\,,
\end{eqnarray}	
where $\Pi_0=P_c+(\eta^2-\kappa)R^2/2-2\kappa Z^2
-2\beta\gamma Z$ is the total pressure,
$\kappa:=\alpha\beta-\gamma^2$, and $P_c$ is an arbitrary
constant. Thus, the plasma pressure is $P_0=\Pi_0-B_0^2/2$.
The continuity equation is satisfied for $\rho=\rho(u_0)$,
since $\bfv_0\cdot\nabla u_0=0$. Moreover, Ohm's law is
satisfied, with
$\bfv_0\times\bfB_0=(\eta/\sqrt{\rho})\nabla u_0$
and $\Phi(u_0)=\Phi_0+\eta\int^{u_0}\rho(g)^{-1/2}\,dg$.

Let us now express the magnetic field $\bfB_0$ in Cartesian coordinates $(x=Rcos\phi,y=Rsin\phi,z=Z)$ 
\begin{equation}
	\bfB_0=\frac{1}{R^2\sqrt{D(u_0)}}
	\begin{pmatrix}
		(2\alpha z+\gamma R^2)x-[H(u_0)-\eta M(u_0)R^2]y\\
		(2\alpha z+\gamma R^2)y+[H(u_0)-\eta M(u_0)R^2]x\\
		R^2[\beta(1-R^2)-2\gamma z]
	\end{pmatrix}.
\end{equation}
Applying the stretching transformation $\bfB=L\bfB_0(L^{-1}\bfx)$, we obtain:
\begin{equation}
	\bfB=\frac{1}{s\sqrt{D(u)}}
	\begin{pmatrix}
		(2\alpha z+\gamma s)x-\frac{a}{b}[H(u)-\eta M(u)s]y\\
		(2\alpha z+\gamma s)y+\frac{b}{a}[H(u)-\eta M(u)s]x\\
		s[\beta(1-s)-2\gamma z]
	\end{pmatrix}.
	\label{B_3d_components}
\end{equation}
where
\begin{eqnarray}
	s:= \frac{x^2}{a^2} + \frac{y^2}{b^2}\,, \quad u = u_0\left(\frac{x}{a},\frac{y}{b},z\right) = \frac{\beta}{4}(s-1)^2+\alpha z^2 + \gamma s z\,. 
\end{eqnarray}
Similarly, applying the same transformation to the velocity field $\bfv_0$ yields the 3D velocity field:
\begin{equation}
	\bfv=\frac{1}{s\sqrt{\rho(u)D(u)}}
	\begin{pmatrix}
		M(u)(2\alpha z+\gamma s)x-\frac{a}{b}[M(u)H(u)-\eta s]y\\
		M(u)(2\alpha z+\gamma s)y+\frac{b}{a}[M(u)H(u)-\eta s]x\\
		sM(u)[\beta(1-s)-2\gamma z]
	\end{pmatrix}.
	\label{v_3d_components}
\end{equation}
We can verify that $\bfB$ and $\bfv$ satisfy the MHD
equilibrium equations. Under the linear transformation
$\bfA(\bfx)=L\bfA_0(\bfx_0)$, where $\bfx_0=L^{-1}\bfx$,
we have
$(\nabla\cdot\bfA)(\bfx)=(\nabla_0\cdot\bfA_0)(\bfx_0)$
and
$[(\bfA\cdot\nabla)\bfA](\bfx)
=L[(\bfA_0\cdot\nabla_0)\bfA_0](\bfx_0)$.
For a scalar field $f(\bfx)=f_0(\bfx_0)$, the gradient
transforms as
$\nabla f(\bfx)=L^{-T}\nabla_0 f_0(\bfx_0)$.
Consequently, $\nabla\cdot\bfB=\nabla\cdot\bfv=0$ and
$\bfv\cdot\nabla\rho(u)
=\rho'(u)\bfv\cdot\nabla u
=\rho'(u)\bfv_0\cdot\nabla_0 u_0=0$,
so that the continuity equation is satisfied.
The momentum equation becomes
\begin{eqnarray}
	\bfB\cdot\nabla\bfB-\rho(u)\bfv\cdot\nabla\bfv
	=L\left[\bfB_0\cdot\nabla_0\bfB_0
	-\rho(u_0)\bfv_0\cdot\nabla_0\bfv_0\right]
	=L(\nabla_0\Pi_0)(\bfx_0)\nn\\
	=\left((\eta^2-\kappa)x,(\eta^2-\kappa)y,
	-4\kappa z-2\beta\gamma\right)^T
	=\nabla\Pi(\bfx)\,.
\end{eqnarray}  
where $\Pi(\bfx)=P_c+(\eta^2-\kappa)(x^2+y^2)/2
-2\kappa z^2-2\beta\gamma z$.
Therefore, the plasma pressure is
\begin{equation}
	P(x,y,z)=\Pi-\frac{B^2}{2}
	=P_c+\frac{\eta^2-\kappa}{2}(x^2+y^2)
	-2\kappa z^2-2\beta\gamma z-\frac{B^2}{2}\,.
	\label{tot_press_3d}
\end{equation}
Finally, to verify Ohm's law, we write
\begin{eqnarray}
	\bfv\times\bfB
	=(L\bfv_0)\times(L\bfB_0)
	=abL^{-T}(\bfv_0\times\bfB_0)
	=\frac{ab\eta}{\sqrt{\rho(u)}}\nabla u
	=\nabla\Phi(u)\,.
\end{eqnarray}
Thus, Ohm's law is satisfied with the electrostatic potential
$\Phi(u)=\Phi_c+ab\,\eta\int^u\rho(g)^{-1/2}\,dg$.
The magnetic and velocity fields share a common family of
invariant surfaces $u=\mathrm{const}$, since
$\bfB\cdot\nabla u=\bfv\cdot\nabla u=0$.

As in \cite{Landreman2026}, we set
$a=\sqrt{1+\epsilon}$ and $b=\sqrt{1-\epsilon}$,
with $0<\epsilon<1$. In this case, the invariant surfaces $u=\mathrm{const}$ are obtained by elliptically
stretching the axisymmetric tori $u_0=\mathrm{const}$, elongating them
in the $x$ direction and compressing them in the $y$ direction.
For $\gamma\neq0$, these surfaces lack reflection symmetry about
the plane $z=0$, owing to the term $\gamma R^2Z$ in the Solov'ev
solution \eqref{Solovev_1}.

Throughout, we assume $\alpha>0$, $\beta>0$, and
$\kappa=\alpha\beta-\gamma^2>0$. We restrict the equilibrium
to the toroidal domain $\mathcal{D}=\{\mathbf{x}:u_a\leq u(\mathbf{x}) \leq u_b\}$, 	
where $u_a=-\beta\gamma^2/(4\kappa)$ is the value of $u$ on the
central curve of the invariant toroidal surfaces located at $(s_a,z_a) = (\alpha\beta/\kappa, -\beta\gamma/(2\kappa))$ and $u_b$ labels
the outermost magnetic surface. For $H(u)>0$
throughout $\mathcal{D}$, $u_b$ should be $u_b<\beta/4$. Also, the additive constant $P_c$ in \eqref{tot_press_3d} can be chosen sufficiently large to ensure positive plasma pressure within a domain of interest.

\begin{figure}[ht]
	\centering
	\hspace{-5mm}
	\includegraphics[scale=0.18]{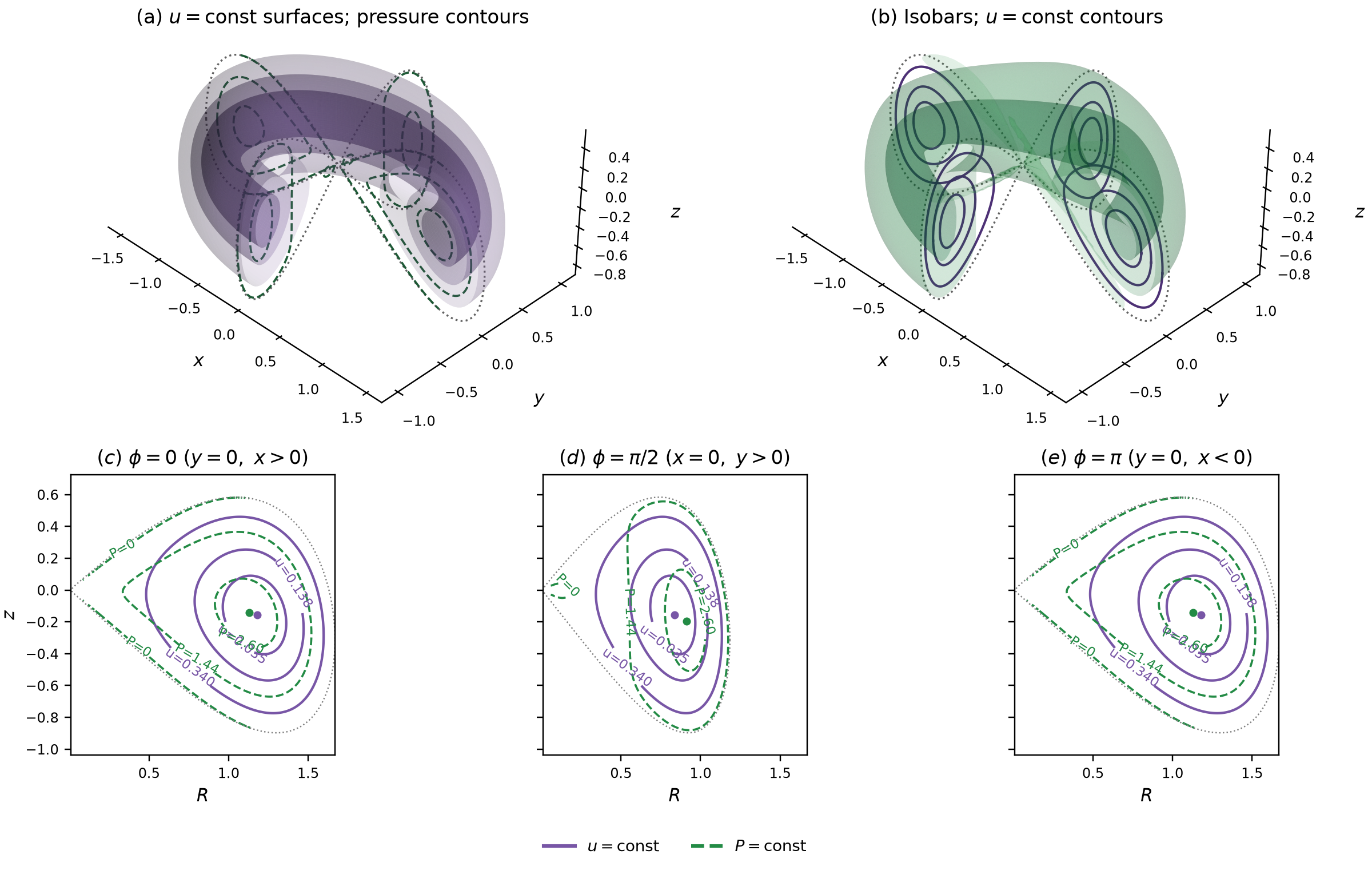}
	\vspace{-5mm}
\caption{\small (a) Common invariant surfaces $u=\mathrm{const}$
	of the magnetic and velocity fields. (b) Isobaric surfaces
	$P=\mathrm{const}$. (c)--(e) Poloidal cross-sections at
	$\phi=0$, $\pi/2$, and $\pi$, respectively, illustrating
	the departure of the isobars (dashed green) from the common
	invariant surfaces (solid purple). The dotted lines denote the surface $u=\beta/4$. }
\label{fig_1}
\end{figure}

Figure~\ref{fig_1} illustrates the common invariant surfaces
$u=\mathrm{const}$ of the magnetic and velocity fields,
together with the isobaric surfaces $P=\mathrm{const}$,
for an equilibrium with constant density and the profile
$	M(u)=M_c
\left[
1-\left((u-u_a)/(u_b-u_a)\right)^{\ell_1}
\right]^{\ell_2}+c_M$, 
where $c_M$ is chosen to avoid singularities in the winding
number profiles. The density is taken to be constant for
simplicity, although any smooth positive function $\rho(u)$
is admissible. This parametrization gives $M(u_a)=M_c+c_M$	 
and $M(u_b)=c_M$. Choosing positive integers $\ell_1,\ell_2$ and imposing
$|c_M|<1$ and $|M_c+c_M|<1$ ensures a smooth 
profile satisfying $M^2(u)<1$ throughout $u_a\leq u\leq u_b$. For the illustrated equilibrium, we choose
$\alpha=1$, $\beta=2$, $\gamma=0.3$, $\epsilon=0.33$,
$M_c=0.2$, $\eta=0.3$, $\ell_1=\ell_2=2$,
$\rho=1$, $P_c=4.683$, and $c_M=0.239$.
These choices ensure that both winding numbers
remain finite throughout the domain. Fig. \ref{fig_1} also includes poloidal cross-sections of the
isosurfaces at the three toroidal angles
$\phi=0,\pi/2,\pi$.
The up--down asymmetry about the equatorial plane $z=0$
results from the nonzero value of $\gamma$.

\subsection{Rotational transform and shear}
A nonconstant profile $M(u)$ allows magnetic shear
to be introduced and controlled when $\eta\neq0$,
while preserving the geometry of the common invariant surfaces. We can compute the rotational transform by identifying an appropriate poloidal angle $\vartheta$ and a toroidal angle $\zeta$ that parametrize the surfaces $u=const.$ This can be done starting from $u(s,z) = (\beta/4)(s-1)^2 +\alpha z^2 +\gamma s z$ and completing squares to obtain $q_1^2 + q_2^2 =q^2$ where
\begin{eqnarray}
	q_1 = s-s_a \,, \quad q_2 = - \frac{2\alpha z +\gamma s}{\sqrt{\kappa}}\,, \quad q = \sqrt{ \frac{4\alpha}{\kappa}(u-u_a)}\,.
\end{eqnarray}
So, the invariant surfaces form concentric circles in the plane $(q_1,q_2)$  and clearly the poloidal angle is  $	\vartheta = atan2(q_2,q_1)$. The poloidal rate of the magnetic field lines is given by
\begin{eqnarray}
	\bfB \cdot \nabla \vartheta = \vartheta_{q_1} \bfB\cdot\nabla q_1 + \vartheta_{q_2} \bfB\cdot \nabla q_2= \frac{2 \sqrt{\kappa}}{\sqrt{D(u)}}\,.
\end{eqnarray}
We can also define a toroidal angle $\varphi = atan2(y/b,x/a)$ for which 
\begin{eqnarray}
	\bfB\cdot\nabla \varphi =  \varphi_x \bfB\cdot\nabla x + \varphi_y \bfB \cdot \nabla y = \frac{H(u)/s - \eta M(u)}{\sqrt{D(u)}}\,,
\end{eqnarray}
which is not constant on surfaces $u=const$ due to the explicit dependence on $s$. %In an analogous way we can find 
%\begin{eqnarray}
%	\bfv \cdot \nabla \varphi = \frac{M(u)H(u)/s-\eta}{\sqrt{\rho(u)}\sqrt{D(u)}}\,,
%\end{eqnarray}
%which is not constant on the $u$ invariant surfaces as well. 
To define an appropriate toroidal angle $\zeta$ for which $\bfB\cdot\nabla \zeta$ is constant on the $u$ level sets we need to introduce a correction $\delta$ such that $\zeta= \varphi-\delta$. To determine this correction we calculate the rate of change of $\varphi$ with respect to $\vartheta$ on a $u=const$ surface:
\begin{eqnarray}
	\frac{d\varphi}{d\vartheta} = \frac{\bfB\cdot\nabla\varphi}{\bfB\cdot \nabla\vartheta} = \frac{H(u)}{2\sqrt{\kappa}s} - \frac{\eta M(u)}{2\sqrt{\kappa}}\,.
\end{eqnarray}
Expressing $s$ as $s=s_a + q(u)cos\vartheta$ and integrating we  find
\begin{eqnarray}
	\varphi(\vartheta)-\varphi_0 =  G(u,\vartheta) - \frac{\eta M(u)}{2\sqrt{\kappa}}(\vartheta-\vartheta_0)\,,
\quad \text{where} \quad
	G(u,\vartheta) = \int_{\vartheta_0}^\vartheta \frac{H(u)d\vartheta}{2 \sqrt{\kappa}\left[s_a +q(u) cos\vartheta\right]}\,.
\end{eqnarray}
So a candidate expression for the correction $\delta$ is $\delta(u,\vartheta) = G(u,\vartheta) + g(\vartheta)$, which should be periodic in $\vartheta$ i.e. $\delta(u,\vartheta+2\pi) = \delta(u,\vartheta)$. We can show that for $s_a>q(u)$, which is equivalent to $u<\beta/4$, $G(u,\vartheta+2\pi) = G(u,\vartheta)+\pi$. Therefore, a suitable choice for $g(\vartheta)$  is $g(\vartheta) = -(\vartheta-\vartheta_0)/2$. With this choice, the corrected toroidal angle $\zeta = \varphi - \delta(u,\vartheta)$ along each magnetic field line reads:
\begin{equation}
	\zeta-\zeta_0
	=
	\frac{\sqrt{\kappa}-\eta M(u)}{2\sqrt{\kappa}}
	(\vartheta-\vartheta_0)\,,
\end{equation}
where $\zeta_0=\varphi_0-\delta(u,\vartheta_0)$. Thus, the toroidal rate of the magnetic field lines is 
\begin{eqnarray}
	\bfB\cdot\nabla\zeta = \frac{\sqrt{\kappa}-\eta M(u)}{2\sqrt{\kappa}}\bfB\cdot\nabla\vartheta\,.
\end{eqnarray}
Consequently, the magnetic winding number or rotational transform
and its derivative are
\begin{eqnarray}
	\iota_B(u)=\frac{d\vartheta}{d\zeta}
	=\frac{\bfB\cdot\nabla\vartheta}{\bfB\cdot\nabla\zeta}
	=\frac{2\sqrt{\kappa}}{\sqrt{\kappa}-\eta M(u)}\,,
	\quad
	\frac{d\iota_B}{du}
	=\frac{2\eta\sqrt{\kappa}\,M'(u)}
	{[\sqrt{\kappa}-\eta M(u)]^2}\,,
\end{eqnarray}
provided that $\sqrt{\kappa}-\eta M(u)\neq0$.
Magnetic shear is therefore nonzero wherever
$\eta M'(u)\neq0$, whereas for $\eta=0$ or constant $M$,
the rotational transform is uniform. In particular, for $\eta=0$ or $M(u)\equiv 0$, we recover
$\iota_B=2$, as in the first equilibrium family of
Ref.~\cite{Landreman2026}.

Similarly, for the velocity field we can find
\begin{eqnarray}
	\bfv \cdot \nabla \vartheta = \frac{2M(u)\sqrt{\kappa}}{\sqrt{\rho(u)}\sqrt{D(u)}}\,,\quad \bfv \cdot\nabla \zeta = \frac{M(u)\sqrt{\kappa}-\eta
	}{\sqrt{\rho(u)}\sqrt{D(u)}}\,,
\end{eqnarray}
thus
\begin{equation}
	\iota_v(u)=
	\frac{2M(u)\sqrt{\kappa}}{M(u)\sqrt{\kappa}-\eta}\,, \quad \frac{d\iota_v}{du} = -\frac{2\eta \sqrt{\kappa}M'(u)}{[\sqrt{\kappa}M(u)-\eta]^2}\,.
\end{equation}
\begin{figure}[ht]
	\centering 
	\includegraphics[scale=0.33]{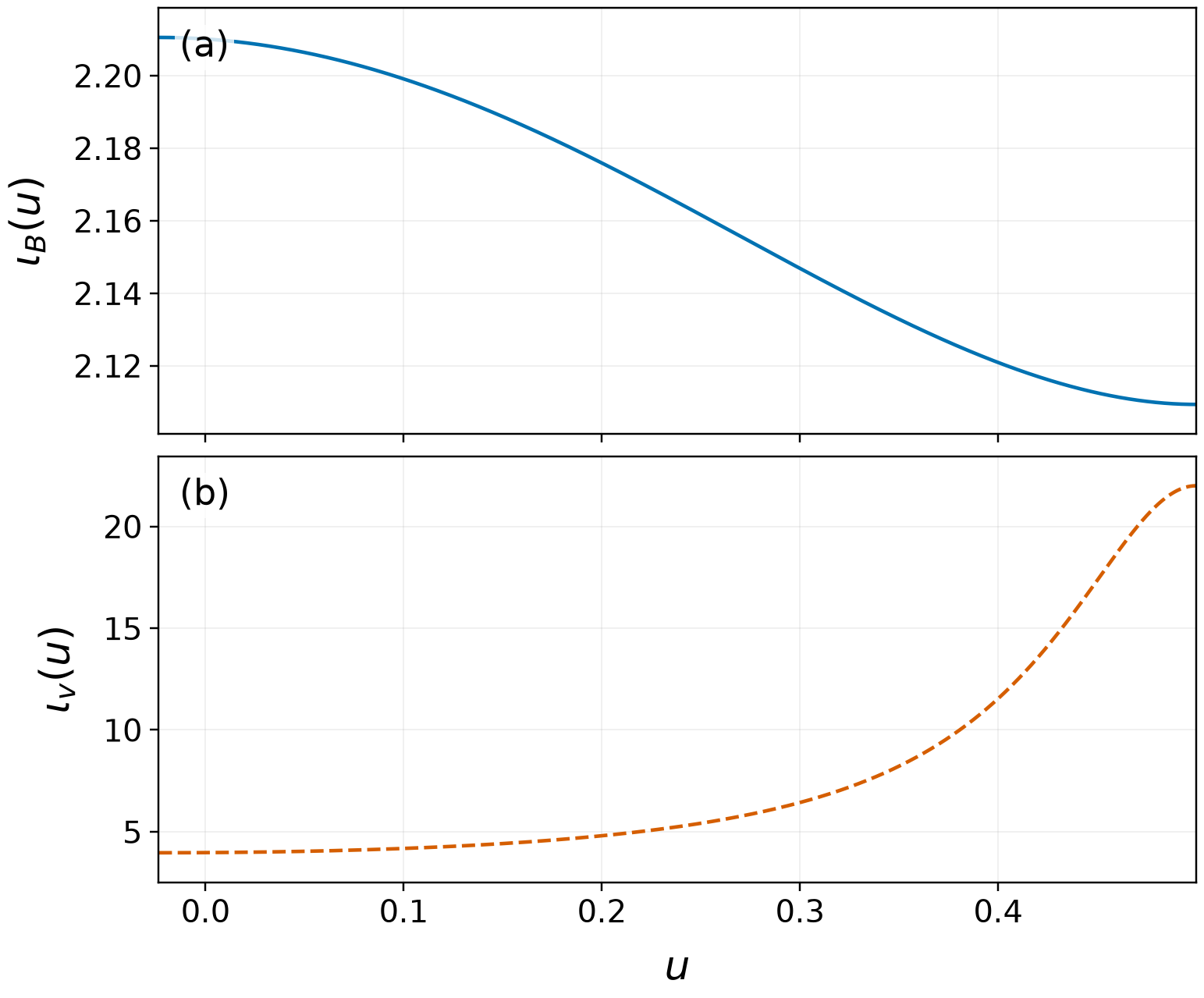}
	\includegraphics[scale=0.33]{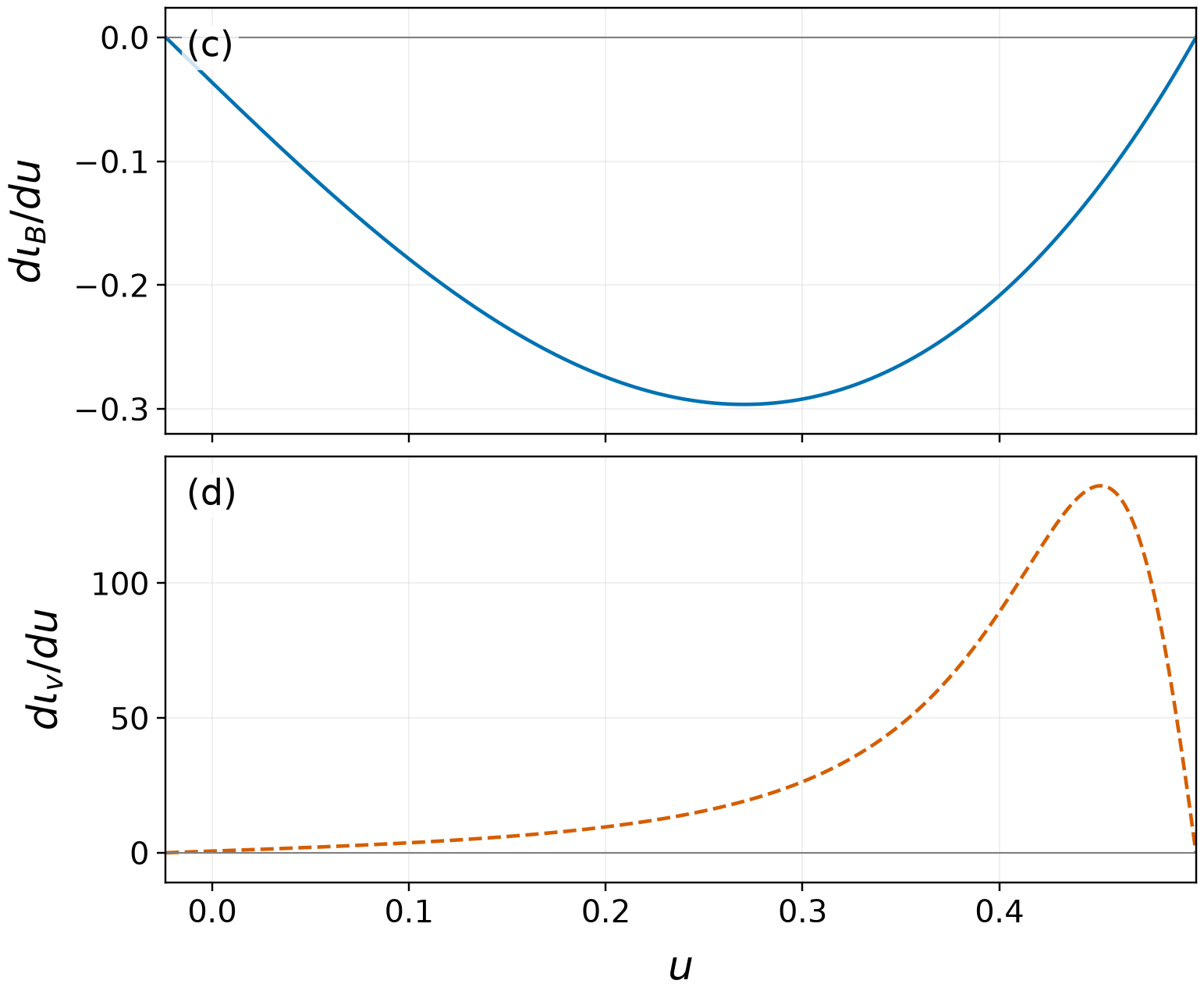}
\caption{\small (a)--(b) Winding numbers $\iota_B$ and $\iota_v$
	and (c)--(d) their corresponding derivatives
	$d\iota_B/du$ and $d\iota_v/du$ as functions of $u$
	for the equilibrium shown in Fig.~\ref{fig_1},
	illustrating magnetic and velocity shear.}
\label{fig_iota}
\end{figure}
Figure~\ref{fig_iota} shows the winding numbers $\iota_B(u)$
and $\iota_v(u)$ and their derivatives. A notable feature of
this class of equilibria is that magnetic and velocity shear,
whenever finite and nonzero, necessarily have opposite signs,
i.e., $(d\iota_B/du)(d\iota_v/du)<0$, while both profiles can be controlled
through the flow parameters and the equilibrium parameters
$\alpha$, $\beta$, and $\gamma$.

\subsection{Equilibria with uniform rotational transform}
Now, let us assume that $M(u)=M=const.$ In this case both $\iota_B$ and $\iota_v$ are constant winding numbers. If these constants are rational numbers, additional single-valued first integrals can be constructed
separately for the magnetic and the velocity fields and their level surfaces generally differ. The intersections of these surfaces with the common surfaces $u=\mathrm{const.}$ define the magnetic field lines and velocity streamlines. For both fields to possess these additional integrals of motion, the following resonance conditions must
be satisfied simultaneously:
\begin{eqnarray}
	\iota_B = \frac{2\sqrt{\kappa}}{\sqrt{\kappa}-\eta M}= \frac{n_B}{m_B}\,, \quad \iota_v =	\frac{2M\sqrt{\kappa}}{M\sqrt{\kappa}-\eta}= \frac{n_v}{m_v}\,, \label{resonance_conditions}
\end{eqnarray}  
where $n_F,m_F$ ($F=(B,v)$) are integers specifying the poloidal and toroidal winding numbers, respectively. In view of \eqref{resonance_conditions} the following conditions hold true: 
\begin{eqnarray}
	\mathbf B\cdot\nabla(n_B\zeta-m_B\vartheta)=0\,,\quad
	\mathbf v\cdot\nabla(n_v\zeta-m_v\vartheta)=0\,.
\end{eqnarray}
Consequently, any function of the form $w_F = w_F(I_{F1},I_{F2})$, where 
\begin{eqnarray}
	I_{F1} = f_F(u) cos(n_F \zeta -m_F \vartheta)\,, \label{I_F1}\\
	I_{F2} = f_F(u) sin(n_F \zeta - m_F \vartheta)\,,\label{I_F2}
\end{eqnarray}
and $f_F(u)$ is a smooth function of $u$, satisfies $\bfB\cdot\nabla w_B=0,
\quad \bfv\cdot\nabla w_v=0$. 

Away from the common axis $u=u_a$, the amplitude \(f_F(u)\) can be any smooth function of $u$, however, in order to extend the spatial invariants smoothly across
$u=u_a$, where $\vartheta$ is not defined, we choose
\begin{equation}
	f_F(u)=f_{F0}\left[\frac{q(u)}{2s_a}\right]^{m_F}\,,
\end{equation}
where $f_{F0}$ are constants and $m_F>0$. Also, since on the planes $(I_{F1},I_{F2})$ the expression $(I_{F1}+c_F)^2 + I_{F2}^2 = const.$ define concentric circles with center located at $(-c_F,0)$, we are motivated to choose 
\begin{eqnarray}
	w_F = (I_{F1}+c_F)^2 + I_{F2}^2\,. \label{W_F}
\end{eqnarray} 

\begin{figure}[ht]
	\centering
	\includegraphics[scale=0.18]{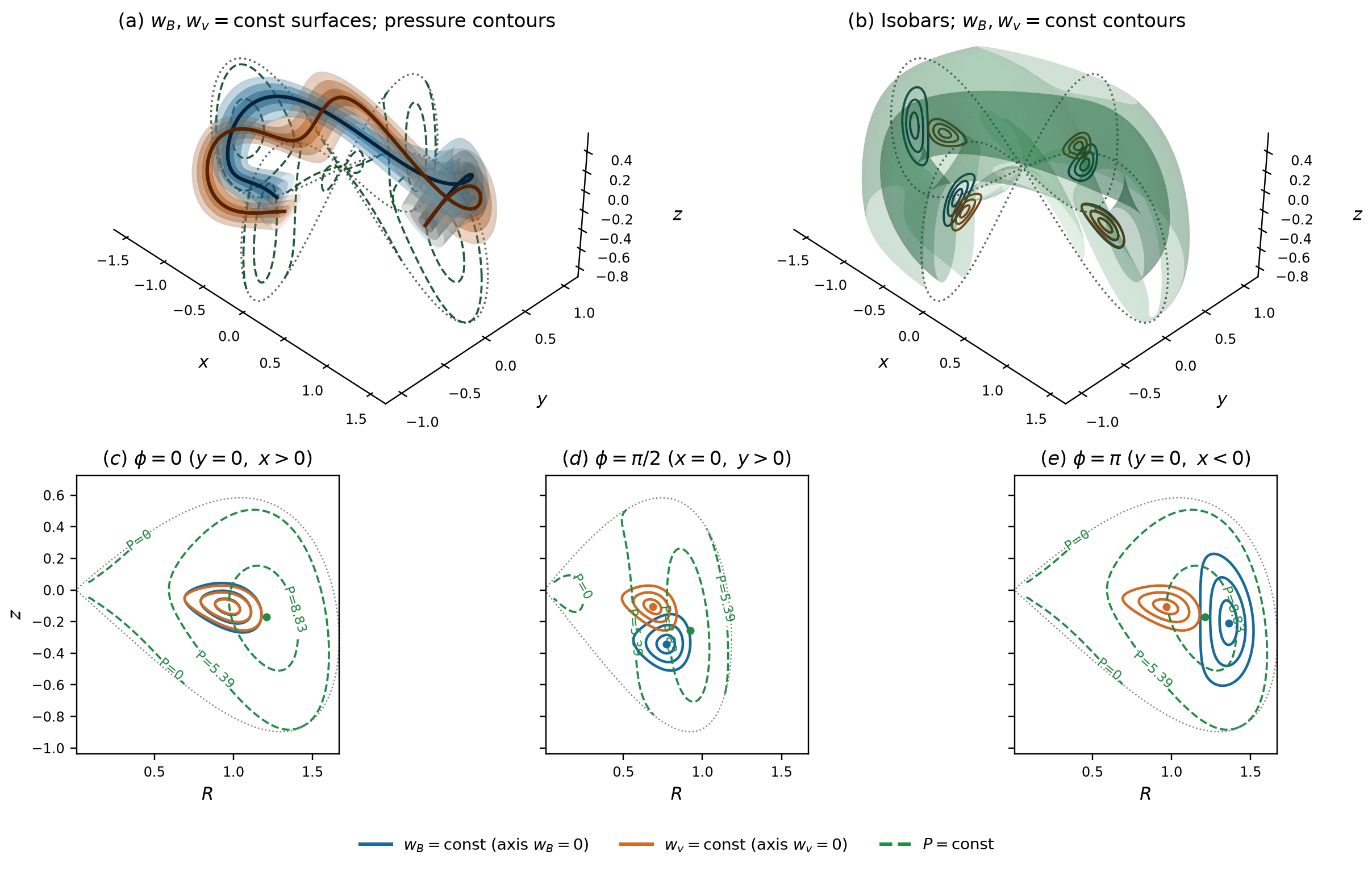}
\caption{\small  (a) The distinct 
	families of magnetic surfaces $w_B=\mathrm{const}$ (blue) 
	and stream surfaces $w_v=\mathrm{const}$ (orange), for an 
	equilibrium satisfying the simultaneous resonance conditions 
	$\iota_B=3$ and $\iota_v=4$. These conditions are obtained by setting 
	$M=\sqrt{2/3}$ and $\eta=\sqrt{\kappa/6}$, with the remaining 
	equilibrium parameters as in Fig.~\ref{fig_1}, except for $P_c=11.637$. (b) The isobaric surfaces for this equilibrium. (c)--(e) 
	Poloidal cross-sections at $\phi=0$, $\pi/2$, and $\pi$, 
	illustrating the distinct geometries of the three surface 
	families.}
	\label{fig_2}
\end{figure}

When the resonance conditions $\iota_B=n_B/m_B$ and
$\iota_v=n_v/m_v$ are satisfied simultaneously, suitable
regular level sets of $w_B$ and $w_v$ form nested toroidal
surfaces around selected closed magnetic field lines and
streamlines, respectively, as illustrated in Fig.~\ref{fig_2}.
For non-parallel flow ($\eta\neq0$) in the regular regime
$M^2<1$, the two rotational transforms are always unequal and thus this construction yields distinct secondary  magnetic and stream surface families, in addition to the
common invariant surfaces $u=\mathrm{const}$. For the illustrated integer resonances, we choose
$c_B=c_v=\epsilon/2$ with $f_{B0}=f_{v0}=1$.
With the adopted phase convention, the selected magnetic
and stream axes pass through the same point in the
$\phi=0$ cross-section, but follow distinct closed curves
in three dimensions.

These secondary surfaces describe the internal organization
of the magnetic field and plasma flow. A magnetic flux tube
is generally crossed by the flow, and a velocity stream tube is
generally crossed by the magnetic field, therefore, neither 
provides a boundary that is both material and magnetic.
By contrast, the common surfaces $u=\mathrm{const.}$ are
tangent to both fields and are candidates for stationary
plasma boundaries.

The distinct secondary surface families
$w_B=\mathrm{const.}$ and $w_v=\mathrm{const.}$ are compatible
with ideal Ohm's law. Indeed,
\begin{equation}
	\bfv\times\bfB
	=
	\frac{ab\eta}{\sqrt{\rho(u)}}\nabla u
	=
	\nabla\Phi(u),
	\qquad
	\Phi'(u)=\frac{ab\eta}{\sqrt{\rho(u)}}.
\end{equation}
For $\eta\neq0$, both fields are tangent to the common
equipotential surfaces $u=\mathrm{const}$, whose 
intersections with the generally distinct invariant surfaces
$w_B=\mathrm{const}$ and $w_v=\mathrm{const}$ define
the paths of magnetic field lines and velocity streamlines,
respectively.

\section{Conclusions}
We have constructed a class of exact 
3D MHD equilibria with nested toroidal magnetic 
surfaces and incompressible flows non-parallel to the magnetic field by elliptically 
stretching an axisymmetric Solov'ev-type equilibrium. Non-parallel flows with a non-constant profile $M(u)$ allow magnetic shear 
to be controlled while preserving the geometry of the common
invariant surfaces, whereas in the static and field-aligned limits 
the rotational transform is uniform. The departure of the 
isobaric surfaces from the magnetic surfaces due to plasma 
flow is illustrated. For a constant flow profile and under simultaneous resonance conditions, 
additional single-valued first integrals are obtained for the 
magnetic and velocity fields, generating distinct families of 
nested toroidal surfaces around selected closed field lines and streamlines, that coexist with the common invariant 
surfaces. The distinct secondary surface
families characterize the internal organization of the
magnetic field and plasma flow, whereas the common
invariant surfaces are candidates for stationary
plasma boundaries.

\section*{Acknowledgments}
The contributions of DAK, AK, and GNT were carried out within 
the framework of the University of Ioannina's participation 
in the National Programme for Controlled Thermonuclear Fusion 
of the Hellenic Republic. The  contribution of AE to this work was undertaken in a personal capacity, independently of and outside the scope of his employment at Renaissance Fusion, and he received no remuneration, funding or institutional support. The views expressed herein are solely those of the author and do not necessarily reflect those of his employer.

\section*{Use of generative AI tools}
Generative AI tools (GPT-6 Astra, OpenAI; Gemini, Google) were used under the authors’ direction to assist with selected analytical derivations and consistency checks, improve the clarity and readability of the manuscript, and develop code for visualizing the solutions. All AI-assisted material incorporated into this manuscript was critically reviewed by the authors, who verified the results and take full responsibility for the scientific content of this work.
%\paragraph{References}
%\mbox{}\par
\printbibliography%[heading=none]
 
\end{document}